\documentclass[aps,pre,reprint,amsmath,amssymb,superscriptaddress,longbibliography,floatfix]{revtex4-2}
\usepackage{bm}
\usepackage{booktabs}
\usepackage{hyperref}
\usepackage{graphicx}
\usepackage{tikz}
\usetikzlibrary{arrows.meta,positioning,calc}
\usepackage[ruled,vlined]{algorithm2e}
\DontPrintSemicolon
\SetKw{Break}{break}
\SetKw{Stop}{terminate}
\newcommand{\mc}{MC$^2$EG}
\newcommand{\dd}{\mathrm{d}}

\newcommand{\E}{\mathbb{E}}

\begin{document}
\title{Multicanonical Monte Carlo ensemble growth of atomistic peptide chains}
\author{Graziano Vernizzi}
\email{Corresponding author: gvernizzi@siena.edu}
\affiliation{Department of Physics and Astronomy, Siena University, Loudonville, New York 12211, USA}
\author{Adam K. Nijhawan}
\affiliation{Department of Chemistry, Northwestern University, Evanston, Illinois 60208, USA} 
\author{Kevin L. Kohlstedt}
\affiliation{Department of Chemistry and International Institute for Nanotechnology, Northwestern University, Evanston, Illinois 60208, USA}
\date{\today}
\begin{abstract}
We extend the multicanonical Monte Carlo ensemble-growth method presented in [Phys. Rev. E 101, 021301(R) (2020)] to atomistically resolved peptide chains in continuous three-dimensional space. Molecular conformations are generated through successive amino acid addition, sampling residue-specific rotational degrees of freedom while preserving prescribed molecular geometry. At each stage of growth, a population of chains of equal length is constructed through a stochastic replication procedure designed to produce a flat population histogram in the joint space of energy and a structural coordinate. The resulting joint density of states provides access to both thermodynamic and structural properties over a range of temperatures through standard Boltzmann reweighting, without requiring separate simulations at each temperature. We also develop a cooperative implementation in which multiple processes contribute to the estimation of a common density of states and the construction of a shared molecular ensemble. The proposed method thus combines atomistic molecular modeling with the advantages of nondynamical, multicanonical ensemble-growth sampling within a unified statistical-mechanical framework.
\end{abstract}
\maketitle

\section{Introduction}\label{sec:intro}
The determination of equilibrium conformational ensembles of peptide chains at atomistic resolution remains a challenging problem in computational statistical physics \cite{henin2022,bussi2020}. Even for relatively short peptides, the large number of accessible conformations and the interplay between intramolecular interactions and configurational entropy give rise to complex free-energy landscapes that are difficult to sample adequately \cite{yang2019}. Molecular dynamics (MD) and Monte Carlo (MC) are among the most widely used computational methods for investigating the statistical properties  of polymer systems \cite{gartner2019}. In conventional Markov-chain Monte Carlo simulations, however, the combined constraints of chain connectivity and excluded-volume interactions can severely limit the efficiency of conformational sampling, particularly for long or collapsed polymers \cite{gartner2019,mavrantzas2021}. Considerable effort has therefore been devoted to the development of specialized Monte Carlo moves, including reptation, kink-jump, crankshaft moves,  concerted rotations, and configurational-bias techniques, aimed at facilitating conformational rearrangements and accelerating equilibration \cite{mavrantzas2021,siepmann1992,liu2004,whitelam2007,glotzer2018}.

An alternative approach is provided by stochastic chain-growth algorithms, in which polymer configurations are constructed sequentially, one monomer at a time, rather than through successive modifications of a complete chain. In the Rosenbluth method \cite{rosenbluth1955}, appropriate statistical weights are introduced to compensate for the sampling bias inherent in the growth procedure. The pruned-enriched Rosenbluth method (PERM) \cite{grassberger1997} substantially improves the sampling of long chains by pruning configurations with small statistical weights and enriching those with large weights, thereby  mitigating the attrition characteristic of direct stochastic chain growth.

Chain-growth algorithms can be broadly classified into depth-first and breadth-first methods. In depth-first approaches, such as PERM, a chain and its descendants are generally grown to their final length before another growth sequence is initiated. In contrast, the ensemble-growth method introduced by Garel and Orland \cite{garel1990} and subsequently developed by Higgs and Orland \cite{higgs1991} constructs an entire population of chains simultaneously, one monomer at a time. The relative multiplicities of configurations are determined by appropriate statistical weights, so that, in the limit of large 
representative populations, the ensemble reproduces the desired equilibrium distribution at each intermediate chain length.

A complementary advancement in Monte Carlo sampling is the introduction of generalized ensembles, designed to explore broad regions of the energy spectrum and alleviate the difficulties associated with sampling rugged free-energy landscapes at a fixed temperature. Multicanonical methods \cite{berg1991,wang2001} exploit the fact that the canonical partition function can be expressed in terms of the density of states (DOS). For a system with discrete energy levels,
\begin{equation}
\label{partition}
Z = \sum_{\{X\}} e^{-\beta H(X)}
  = \sum_E g(E)e^{-\beta E},
\end{equation}
where $H(X)$ is the configurational energy of state $X$, $\beta=1/(k_B T)$, $k_B$ is the Boltzmann constant, and $g(E)$ is the density of states. The corresponding expression for continuous systems is obtained by replacing the sums with integrals over the appropriate measures. The underlying principle of multicanonical sampling is to assign configurations statistical weights proportional to the reciprocal of the DOS,
\begin{equation}
P(X)\propto \frac{1}{g(E(X))}
             \propto e^{-S(E(X))/k_B},
\end{equation}
where $S(E)=k_B\ln g(E)$ is the microcanonical entropy, up to an additive constant. Unlike conventional Boltzmann sampling, this choice produces, for an exact DOS, a uniform distribution in energy space. Since the DOS is temperature independent for a fixed Hamiltonian, its determination allows canonical thermodynamic quantities to be obtained 
over a range of temperatures by direct Boltzmann reweighting. The Wang--Landau algorithm \cite{wang2001} provides a widely used realization of this principle, while multicanonical PERM \cite{bachmann2003} and flatPERM \cite{prellberg2004} combine flat-histogram sampling with stochastic chain growth.

In Ref.~\cite{vernizzi2020}, the breadth-first ensemble-growth method was generalized to the multicanonical ensemble, giving rise to the multicanonical Monte Carlo ensemble-growth (\mc{}) method. Its central feature is the recursive determination of the DOS at successive chain lengths, followed by stochastic replication of the newly generated configurations according to their statistical weights. Unlike conventional Monte Carlo methods based on successive transitions between configurations of a complete chain, ensemble growth avoids the requirement for barrier crossing through local conformational rearrangements. The statistical efficiency of the method instead depends on maintaining conformational diversity and adequately sampling the accessible configurational space at each stage of growth. Although the original formulation is not restricted to discrete systems, its numerical applications were limited to interacting self-avoiding walks and 
simplified heteropolymer models on square and cubic lattices.

Generalized-ensemble methods have previously been applied to peptide thermodynamics \cite{okamoto1995,rathore2003},
and Wang--Landau sampling has been generalized to continuous off-lattice systems \cite{shell2002}. Sequential Monte Carlo methods have also been employed to construct weighted protein conformational ensembles \cite{lin2008}, while atomistically resolved conformational ensembles of proteins have been constructed through hierarchical assembly of presampled molecular fragments \cite{pietrek2020,pietrek2023}. Recent developments also include probabilistic chain growth based on molecular dynamics simulations of short peptide fragments \cite{pmd2024}, and the refinement of atomistic conformational ensembles using experimental constraints \cite{idp2025}. The present approach differs from these methods in that the molecular ensemble and its DOS are constructed together through successive residue addition, with the DOS of the preceding generation determining the statistical weights of the next.

In this work, we extend \mc{} to atomistically resolved peptide chains in continuous three-dimensional space. The growth procedure preserves the molecular geometry and chemical identity of the constituent residues while sampling their rotational degrees of freedom. Moreover, we generalize the recursive determination of the DOS from energy space to the joint space of energy and a structural observable, thereby incorporating structural information directly into the multicanonical sampling procedure. Finally, by separating the estimation of the DOS from population selection, we develop a cooperative implementation in which multiple processes contribute to the construction of a common DOS and a shared molecular ensemble, without requiring repeated molecular energy evaluations during 
population selection.  
The present work focuses on the statistical-mechanical formulation and computational implementation of the method.
Applications to specific peptide and protein systems will be presented in a separate publication.

\section{Statistical-mechanical framework}\label{sec:theory}
\subsection{Configurational measure and density of states}
Let $X_n$ denote a configuration of a peptide chain comprising the first $n$ residues of a prescribed sequence, and let $\mathcal H_n(X_n)$ be its configurational energy. We consider a molecular representation in which bond lengths, bond angles, and other specified internal constraints are incorporated into the growth operation. The addition of the $n$th amino acid to a parent configuration $X_{n-1}$ is represented by the growth operation
\begin{equation}
 X_n=\mathcal G_n(X_{n-1},\bm\theta_n),
 \label{eq:growth}
\end{equation}
where $\bm\theta_n=(\theta_{n,1},\ldots,\theta_{n,d_n})$ is a set of $d_n$ residue-dependent rotation angles, as discussed in Sec.~\ref{sec:molecular}. We refer to $X_{n-1}$ and $X_n$ as the parent and child configurations, respectively. Each angle is sampled independently and uniformly over $[0,2\pi)$. Unlike the lattice applications of Ref.~\cite{vernizzi2020},
sampling in continuous configurational space requires the specification of an integration measure. We choose the normalized elementary growth measure
\begin{equation}
 \dd\nu_n(\bm\theta_n)=\prod_{j=1}^{d_n}\frac{\dd\theta_{n,j}}{2\pi},
 \qquad \int\dd\nu_n=1.
 \label{eq:angular}
\end{equation}
Let $\mathcal{C}_n$ denote the accessible configurational space of a chain of $n$ residues, parametrized by the rotation angles introduced during its growth. The configurational measure $\dd\mu_n$ is induced by the successive growth operations and the corresponding elementary angular measures. For any function $f$ on $\mathcal{C}_n$, we have
\begin{equation}
 \int_{\mathcal{C}_n}\dd\mu_n\, f(X_n)
 =
 \int_{\mathcal{C}_{n-1}}\dd\mu_{n-1}
 \int_{X_n\in\mathcal{C}_n}\dd\nu_n\, f(X_n),
 \label{eq:measure}
\end{equation}
where $X_n=\mathcal G_n(X_{n-1},\bm\theta_n)$.
The accessible configurational volume is therefore 
\begin{equation}
 \Omega_n\equiv\int_{\mathcal{C}_n}\dd\mu_n\leq 1,
\end{equation}
with equality in the absence of steric restrictions. As in the original lattice formulation \cite{vernizzi2020}, self-avoidance is imposed recursively at each stage of growth.

The initial configuration at $n=0$ is fixed and has unit measure, thereby eliminating the overall translational and rotational degrees of freedom. The resulting measure defines a configurational volume with respect to the normalized angular measure within the prescribed molecular representation, excluding the vibrational degrees of freedom not sampled during growth and the momentum degrees of freedom. Using an unnormalized angular measure would instead multiply the DOS by $(2\pi)^D$, where $D=\sum_{k=1}^n d_k$.

In addition to the energy, we consider a scalar structural observable $\mathcal R_n(X)$ characterizing the spatial dimensions of the chain, such as its radius of gyration or
end-to-end distance. We define the joint density of states as
\begin{equation}
g_n(E,R)=
\int_{\mathcal{C}_n}\dd\mu_n\,
\delta\bigl(E-\mathcal{H}_n(X)\bigr)
\delta\bigl(R-\mathcal{R}_n(X)\bigr).
\label{eq:dos}
\end{equation}
The energy DOS is recovered by marginalization, $g_n(E)=\int\dd R\,g_n(E,R)$, while integration over both variables yields the accessible configurational volume $\Omega_n$. For numerical purposes, we partition the $(E,R)$ space into bins of equal area $\Delta E\Delta R$ and define
\begin{equation}
 G_n(b)=\int_b\dd E\,\dd R\,g_n(E,R),\qquad
 \overline g_n(b)=\frac{G_n(b)}{\Delta E\Delta R},
 \label{eq:bin}
\end{equation}
Here, $G_n(b)$ is the integrated DOS within bin $b$, and
$\overline g_n(b)$ is its average density. The former is
dimensionless and will be used throughout the growth recursion.
By construction, $\Omega_n=\sum_b G_n(b)$.

\subsection{Recursive determination of the DOS}\label{sec:recursion}
Let $B_{n-1}$ denote the number of bins with nonzero DOS at chain length $n-1$, and let $b(X)$ denote the bin containing configuration $X$. Following the multicanonical sampling prescription of Ref.~\cite{vernizzi2020}, configurations are sampled with a probability density proportional to the inverse of the DOS. The normalization follows immediately from
\begin{equation}
\int_{\mathcal{C}_{n-1}}
\frac{\dd\mu_{n-1}}{G_{n-1}[b(X)]}
=\sum_b\frac{G_{n-1}(b)}{G_{n-1}(b)}
=B_{n-1},
\end{equation}
where the sum extends over the $B_{n-1}$ bins with nonzero DOS. The normalized multicanonical measure for the parent ensemble is therefore
\begin{equation}
\dd\pi_{n-1}=
\frac{\dd\mu_{n-1}}{B_{n-1}G_{n-1}[b(X)]}.
\label{eq:muca}
\end{equation}
By construction, each supported bin is sampled with equal probability $1/B_{n-1}$, while the conditional distribution of configurations within each bin is determined by the
underlying configurational measure $\mu_{n-1}$.

Consider $M$ parent configurations $X_\alpha$ ($\alpha=1,\ldots,M$) at generation $n-1$, sampled according to Eq.~\eqref{eq:muca}. Throughout the following, Greek indices label individual configurations, with the generation index suppressed for simplicity. From each parent, we attempt $z$ extensions according to the angular measure in Eq.~\eqref{eq:angular}. The resulting child configurations are denoted by
$X_{\alpha\lambda}=\mathcal G_n(X_\alpha,\bm\theta_{\alpha\lambda})$,
with $\lambda=1,\ldots,z$. We denote the corresponding parent and child bins by
$b_\alpha$ and $b_{\alpha\lambda}$, respectively. From Eqs.~\eqref{eq:measure} and \eqref{eq:muca},
\begin{align}
G_n(b)={}&B_{n-1}
\int_{\mathcal{C}_{n-1}}\dd\pi_{n-1}\,
G_{n-1}[b(X)] \nonumber\\
&\times\int_{X_c\in\mathcal{C}_n(b)}\dd\nu_n,
\label{eq:identity}
\end{align}
where $X_c=\mathcal{G}_n(X,\bm{\theta})$ and $\mathcal{C}_n(b)$ denotes the subset of accessible configurations belonging to bin $b$. The inner integral extends over all rotation angles that generate children in $\mathcal{C}_n(b)$. Thus, the parent DOS compensates for the nonuniform configurational sampling of the parents. To evaluate Eq.~\eqref{eq:identity} by Monte Carlo sampling, we introduce the weighted histogram
\begin{equation}
 H_n(b)=
 \sum_{\substack{\alpha,\lambda\\b_{\alpha\lambda}=b}}
 \widehat G_{n-1}(b_\alpha),
 \label{eq:hist}
\end{equation}
where the sum extends over all admissible children in bin $b$. The corresponding DOS estimator is
\begin{equation}
 \widehat G_n(b)=\frac{B_{n-1}}{Mz}H_n(b).
 \label{eq:normalized}
\end{equation}
The denominator $Mz$ includes all attempted extensions, including those excluded by steric or energetic constraints.

In practice, $B_{n-1}$ denotes the number of occupied bins in the estimated DOS. The initial conditions are $G_0(b_0)=1$ and $B_0=1$. For an exact parent DOS and parent configurations whose marginal
distributions follow Eq.~\eqref{eq:muca}, the estimator in
Eq.~\eqref{eq:normalized} is unbiased for a fixed number of
growth attempts, irrespective of correlations between the parent
configurations. In practice, statistical errors in the estimated
DOS and finite-population representation of the parent ensemble
may propagate through successive generations. Increasing $z$ reduces the sampling uncertainty associated with the growth of individual parents, whereas increasing the population size and averaging over independently grown ensembles help mitigate the statistical effects of genealogical correlations \cite{higgs1991}.

Equation~\eqref{eq:normalized} is the continuous-space Monte Carlo counterpart of summing over all growth directions in the lattice method of Ref.~\cite{vernizzi2020}, with the
discrete counting measure replaced by a normalized angular measure.

\subsection{Multicanonical replication}
The child proposal measure is $\dd\pi_{n-1}\dd\nu_n$, restricted to accessible configurations. In analogy with Ref.~\cite{vernizzi2020}, we assign each
admissible child configuration a replication weight
\begin{equation}
 w_n=\gamma_n\frac{G_{n-1}(b_\alpha)}
 {G_n(b_{\alpha\lambda})}
 \label{eq:ratio}
\end{equation}
where $\gamma_n$ is a population control factor. Multiplying the child proposal measure
$\dd\pi_{n-1}\dd\nu_n$ by this weight compensates for the multicanonical sampling of the parents and recovers, after normalization, the multicanonical measure $\dd\pi_n$.
As in the original method, the DOS ratios telescope along each growth history.

Let $B_n$ be the number of occupied bins in the child histogram and $M_n^\star$ the desired population size. Substituting Eq.~\eqref{eq:normalized} into Eq.~\eqref{eq:ratio} and imposing an expected population of $M_n^\star$ yields
\begin{equation}
 \gamma_n=\frac{M_n^\star B_{n-1}}{MzB_n},
 \qquad
 \boxed{
 w_{\alpha\lambda}=\frac{M_n^\star}{B_n}
 \frac{\widehat G_{n-1}(b_\alpha)}
 {H_n(b_{\alpha\lambda})}.
 }
 \label{eq:selection}
\end{equation}

Following Ref.~\cite{higgs1991}, each child is replicated $\lfloor w_{\alpha\lambda}\rfloor$ times, with one additional replica generated with probability $w_{\alpha\lambda}-\lfloor w_{\alpha\lambda}\rfloor$ (Bernoulli sampling). For a fixed pool of candidate configurations, the mean replication multiplicity is
$\E[m_{\alpha\lambda}]=w_{\alpha\lambda}$. The expected population of each occupied bin is therefore
\begin{equation}
 \E[N_n(b)]=
 \sum_{\substack{\alpha,\lambda\\b_{\alpha\lambda}=b}}
 w_{\alpha\lambda}
 =\frac{M_n^\star}{B_n}.
 \label{eq:flat}
\end{equation}
Summing over all occupied bins gives an expected total population of $M_n^\star$. Equation~\eqref{eq:flat} establishes histogram flatness in expectation for a single
selection pass. As in other flat-histogram methods, however, flatness alone
does not establish convergence of the estimated DOS
\cite{belardinelli2007}. In particular, replication increases
the statistical representation of a configuration without
introducing additional conformational diversity. Adequate
sampling therefore depends on both the population size and
the diversity of the generated molecular extensions.

\subsection{Canonical reweighting}
For a temperature-independent configurational Hamiltonian, the canonical partition function is
\begin{equation}
 Z_n(\beta)=\int\dd E\,\dd R\,g_n(E,R)e^{-\beta E},
 \quad \beta=(k_{\mathrm B}T)^{-1}.
 \label{eq:z}
\end{equation}
Once the joint DOS $g_n(E,R)$ is known, the thermal average of any
observable $A(E,R)$ can be computed at arbitrary temperature
$T$ through Boltzmann reweighting:
\begin{equation}
 \langle A\rangle_T=Z_n^{-1}\int\dd E\,\dd R\,g_n(E,R)
 A(E,R)e^{-\beta E}.
 \label{eq:thermal}
\end{equation}
Of particular interest are the configurational contribution
to the heat capacity and the equilibrium probability density
of the structural coordinate $R$:
\begin{align}
 C_{V,n}^{\mathrm{conf}}(T)&=\frac{\langle E^2\rangle_T-\langle E\rangle_T^2}
 {k_{\mathrm B}T^2},\label{eq:cv}\\
 \rho_n(R;T)&=\frac{1}{Z_n}\int\dd E\,g_n(E,R)e^{-\beta E}.
 \label{eq:pr}
\end{align}
The latter provides all moments of $R$ as well as the
associated free-energy profile
$F_n(R;T)=-k_{\mathrm B}T\ln[\rho_n(R;T)/\rho_{\rm ref}]$,
where $\rho_{\rm ref}$ is an arbitrary reference density.

The joint DOS thus provides the equilibrium distribution of the structural observable over a range of temperatures from a single simulation. Moreover, including $R$ explicitly in the multicanonical replication weights promotes the sampling of structurally distinct configurations within the same energy range. The formulation generalizes naturally
to additional collective variables.

For the discretized DOS, canonical integrals are approximated by sums over bins with weights $G_n(b)e^{-\beta E_b}$, where $E_b$ is the representative energy of bin $b$. The accuracy of the resulting thermal averages depends on the bin resolution and the statistical sampling of
thermodynamically relevant configurations.

\section{Atomistic growth of peptide chains}\label{sec:molecular}
In contrast to the lattice models studied in Ref.~\cite{vernizzi2020}, peptide conformations are represented here by the positions of their constituent atoms. Molecular structures are constructed from amino acid templates with prescribed covalent bond lengths and angles and
residue-specific rotational degrees of freedom \cite{nemethy1992,irback2006,vitalis2009}. The N- and C-termini are capped with acetyl (ACE) and N-methylamide (NME) groups, respectively. Growth begins at $n=0$ with an ACE--NME seed. At each subsequent generation $n$, the terminal NME group is removed and replaced by a template comprising residue $A_n$ and a new NME cap:
\begin{equation}
 \begin{split}
 &\mathrm{ACE}-A_1-\cdots-A_{n-1}-\mathrm{NME}\\
 &\quad\longrightarrow\mathrm{ACE}-A_1-\cdots-A_n-\mathrm{NME}.
 \end{split}
 \label{eq:caps}
\end{equation}
The geometry of the existing chain is preserved, and the peptide remains capped at each stage of growth, thereby avoiding free, charged terminal groups.

The incoming residue $A_n$ is attached to the parent chain using the terminal carbonyl group as a local reference frame. The nitrogen atom of the incoming residue is positioned in
the carbonyl plane at a C--N bond length of $1.33$~\AA\ and an N--C--O bond angle of $123.5^\circ$. The incoming residue is then rigidly rotated to align its N--C$_\alpha$--H
plane with the C--C$_\alpha$--O plane of the parent chain. For the initial ACE group, the methyl carbon takes the place of C$_\alpha$; for an incoming proline residue, C$_\delta$
replaces the amide hydrogen in defining the plane. A subsequent in-plane rotation establishes the relative orientation of the two peptide units in the trans configuration.

\begin{figure}[t]
\centering
\begin{tikzpicture}[x=0.96cm,y=0.82cm,>=Latex,every node/.style={font=\scriptsize},bond/.style={line width=.65pt},old/.style={text=black!75},added/.style={text=blue!65!black},capstyle/.style={text=black!55}]
\node[old] (p) at (0,2.5) {$\cdots$};
\node[old] (a) at (.60,2.5) {$\mathrm C_\alpha$};
\node[old] (c) at (1.36,2.5) {C};
\node[old] (o) at (1.36,3.22) {O};
\node[capstyle] (n) at (2.13,2.5) {NH};
\node[capstyle] (m) at (3.12,2.5) {$\mathrm{CH}_3$};
\draw[bond] (p)--(a)--(c);\draw[bond,double,double distance=1.2pt] (c)--(o);
\draw[bond,black!55] (c)--(n)--(m);
\node[anchor=west] at (3.65,2.50) {parent};
\draw[black!45,densely dashed,rounded corners=2pt] (1.81,2.12) rectangle (3.53,2.88);
\node[capstyle] at (2.65,3.05) {remove NME};
\draw[->,thick] (1.33,2.16)--(1.33,1.50);
\node[old] (p2) at (0,.65) {$\cdots$};
\node[old] (a2) at (.60,.65) {$\mathrm C_\alpha$};
\node[old] (c2) at (1.36,.65) {C};
\node[old] (o2) at (1.36,1.37) {O};
\node[added] (n2) at (2.13,.65) {NH};
\node[added] (a3) at (2.95,.65) {$\mathrm C_\alpha$};
\node[added] (r) at (2.95,1.43) {$\mathrm{R}_{\mathrm{side}}$};
\node[added] (c3) at (3.73,.65) {C};
\node[added] (o3) at (3.73,1.37) {O};
\node[capstyle] (n3) at (4.45,.65) {NH};
\node[capstyle] (m3) at (5.42,.65) {$\mathrm{CH}_3$};
\draw[bond] (p2)--(a2)--(c2);\draw[bond,double,double distance=1.2pt] (c2)--(o2);
\draw[bond,blue!65!black] (c2)--(n2)--(a3)--(c3);\draw[bond,blue!65!black] (a3)--(r);\draw[bond,blue!65!black,double,double distance=1.2pt] (c3)--(o3);
\draw[bond,black!55] (c3)--(n3)--(m3);
\draw[->,blue!65!black] (2.28,.15) arc[start angle=210,end angle=510,x radius=.17cm,y radius=.14cm];
\node[added] at (2.51,-.15) {$\phi_n$};
\draw[->,blue!65!black] (3.10,.15) arc[start angle=210,end angle=510,x radius=.17cm,y radius=.14cm];
\node[added] at (3.33,-.15) {$\psi_n$};
\draw[blue!65!black,line width=.4pt] (2.1,-.48)--(3.77,-.48);
\node[added] at (2.95,-.69) {added residue $A_n$};
\node[capstyle] at (4.94,-.15) {new NME};
\end{tikzpicture}
\caption{Schematic illustration of atomistic residue addition. The terminal NME cap is replaced by the incoming residue $A_n$ and a new NME cap. Conformational sampling is performed through rotations about the backbone ($\phi_n,\psi_n$) and side-chain bonds, subject to residue-specific constraints. $\mathrm{R}_{\mathrm{side}}$ denotes the amino acid side chain. The diagram illustrates molecular connectivity rather than
actual bond lengths and angles.}
\label{fig:growth}
\end{figure}
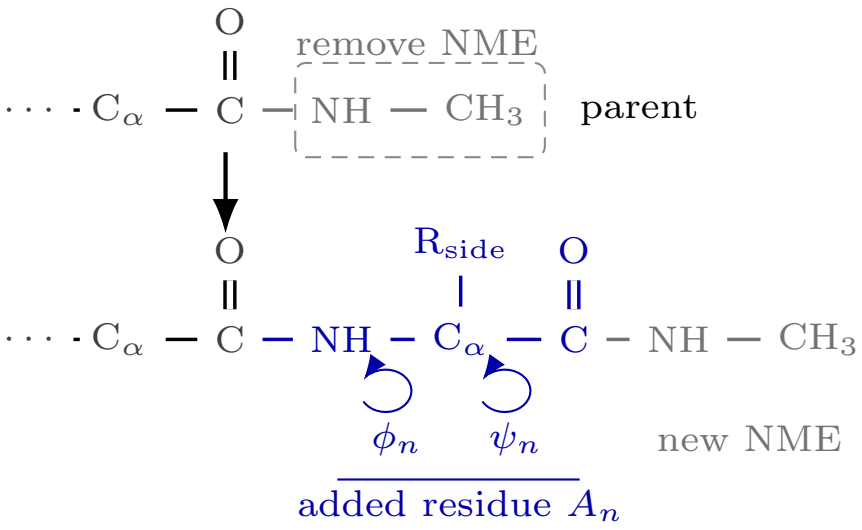

Conformational variations are generated by successive rotations about selected molecular bonds. Using Rodrigues' rotation formula, the position $\bm r$ of an atom rotated by an angle $\theta$ about a unit axis $\hat{\bm u}$ passing through $\bm r_0$ becomes
\begin{align}
 \bm r' = \bm r_0
 &+\bm v\cos\theta
 +(\hat{\bm u}\times\bm v)\sin\theta\nonumber\\
 &+\hat{\bm u}(\hat{\bm u}\cdot\bm v)(1-\cos\theta),
 \label{eq:rodrigues}
\end{align}
where $\bm v=\bm r-\bm r_0$. Each rotation acts on the appropriate subset of atoms,
preserving the prescribed covalent bond lengths and angles while varying the molecular conformation. The angular vector $\bm\theta_n$ introduced in Eq.~\eqref{eq:growth} comprises
backbone and residue-specific side-chain rotations. The number $d_n$ of sampled rotational degrees of freedom depends on the amino acid, as reported in Table~\ref{tab:angles}. At each growth attempt, a new angular vector is sampled according to Eq.~\eqref{eq:angular}.
Figure~\ref{fig:growth} illustrates the molecular construction.

\begin{table}[t]
 \caption{Number of rotational degrees of freedom $d$ sampled for each amino acid in the present molecular representation. All histidine variants have $d=4$.}
 \label{tab:angles}
 \begin{ruledtabular}
 \begin{tabular}{lrlrlr}
 Residue & $d$ & Residue & $d$ & Residue & $d$\\ \hline
 ALA&3&GLN&5&PHE&4\\
 ARG&6&GLU&5&PRO&1\\
 ASN&4&GLY&2&SER&4\\
 ASP&4&HIS&4&THR&3\\
 CYS&4&ILE&6&TRP&4\\
 LEU&4&TYR&5&VAL&3\\
 MET&6&LYS&6&&\\
 \end{tabular}
 \end{ruledtabular}
\end{table}

The statistical-mechanical formulation is independent of the choice of molecular Hamiltonian and requires only the evaluation of the energy $E$ and structural coordinate $R$ of each generated configuration. In the present work, the configurational energy of each capped peptide is evaluated using the c-ABSINTH implicit-solvent Hamiltonian \cite{vitalis2009absinth,choi2019}, which incorporates residue-specific backbone dihedral correction maps, as implemented in the CAMPARI molecular simulation package \cite{vitalis2009,campari}. The energy of the entire system is evaluated at each growth stage, accounting for interactions introduced by the incoming residue, replacement of the terminal cap, and interactions with counterions, where applicable.  Self-avoidance is implemented in the atomistic representation by discarding configurations whose energy exceeds a prescribed upper cutoff $E_{\max}$, chosen to exclude configurations with severe steric overlaps. This procedure constitutes the continuous-space counterpart of the self-avoidance constraint employed in the original lattice formulation \cite{vernizzi2020}. The cutoff is chosen sufficiently high to avoid excluding physically relevant conformations. All admissible configurations contribute to the DOS before multicanonical population selection. Unlike conventional Monte Carlo sampling, the growth procedure does not involve Metropolis acceptance--rejection moves.

\section{Multicanonical ensemble construction}
\label{sec:algorithm}

\subsection{Two-stage growth and selection}
At each generation $n$, the growth procedure consists of two stages. During the \emph{DOS estimation} stage, $z$ independent extensions are attempted for each of the $M$ parent configurations, and the weighted histogram of Eq.~\eqref{eq:hist} is accumulated. The resulting DOS, obtained from Eq.~\eqref{eq:normalized}, determines the replication weights in Eq.~\eqref{eq:selection} for the subsequent \emph{multicanonical population selection} stage. The selected configurations form the parent ensemble for the next generation.

As the peptide chain grows, the support of the joint DOS may expand, making a fixed population size insufficient to represent all occupied bins. We therefore introduce a target population
\begin{equation}
 M_n^\star=\max(M_0,P_{\rm bin}B_n),
 \label{eq:target}
\end{equation}
where $M_0$ is the nominal population size and $P_{\rm bin}$ specifies the desired average number of configurations per occupied bin. The actual population fluctuates about this target as a result of stochastic replication. For independent replication events, the relative standard deviation
of the population of each bin is bounded by $1/\sqrt{P_{\rm bin}}$.

To ensure adequate representation of the sampled $(E,R)$ space, the selected population is retained if all occupied bins are represented, a minimum
population size is attained, and the histogram satisfies a flatness criterion. The latter is based on Pearson's statistic
\begin{equation}
 \chi^2=\sum_b\frac{[N_n(b)-\overline N_n]^2}
 {\overline N_n},
 \qquad \overline N_n=\frac{M_n}{B_n},
\end{equation}
where $M_n$ is the total number of selected configurations. Since stochastic replication does not produce independent multinomial counts, this criterion serves as a diagnostic of histogram uniformity rather than DOS convergence. If these conditions are not satisfied, the target population is increased by a factor $f>1$ and the selection is repeated, up to a prescribed maximum number of passes. Repeating the selection from the same set of children requires no additional energy evaluations and leaves the estimated DOS unchanged. Repeated selection therefore improves the population representation of the sampled bins without introducing new molecular configurations. Furthermore, the expectation in Eq.~\eqref{eq:flat} applies to individual selection passes
before conditioning on the acceptance criteria.

For numerical stability, the weighted histogram and the DOS are represented logarithmically. Defining the entropy $S_n(b)=\ln\widehat G_n(b)$, Eq.~\eqref{eq:normalized} becomes
\begin{equation}
 S_n(b)=\ln H_n(b)-\ln(Mz)+\ln B_{n-1},
 \label{eq:log}
\end{equation}
where $\ln H_n(b)$ is evaluated using standard log-sum-exp techniques.

\subsection{Energy rescaling}

As the chain grows, the increasing number of occupied energy bins, together with the population criterion in Eq.~\eqref{eq:target}, may substantially increase the computational cost. This can be mitigated by introducing the energy per residue $\varepsilon=E/n$ and discretizing the DOS with a fixed bin width $\Delta\varepsilon$. Under this transformation, the joint DOS becomes
\begin{equation}
 g_n^{(\varepsilon)}(\varepsilon,R)
 =n\,g_n(n\varepsilon,R).
 \label{eq:jacobian}
\end{equation}
Canonical reweighting is then performed using the Boltzmann factor $\exp(-\beta n\varepsilon)$. The reduction in the number of energy bins comes at the
expense of a coarser resolution in total energy, $n\Delta\varepsilon$, which must be chosen carefully when investigating low-temperature properties.
An analogous rescaling could be introduced for the structural coordinate $R$, although this is not pursued in the present work.

\subsection{Cooperative sampling}

The separation of DOS estimation from population selection, together with the additive nature of the weighted histogram in Eq.~\eqref{eq:hist}, lends itself naturally to cooperative parallel computation. For $W$ concurrent processes
(hereafter referred to as {\it workers}), the histogram can be expressed as
\begin{equation}
 H_n(b)=\sum_{k=1}^{W}H_n^{(k)}(b),
 \label{eq:parallel}
\end{equation}
where $H_n^{(k)}(b)$ is the contribution of the $k$th worker, which independently generates molecular extensions and evaluates their energies. Once the prescribed $Mz$ growth attempts have been completed, the collectively
estimated DOS is used to construct the next generation.

Unlike parallel schemes based on independent growth simulations, this approach allows multiple workers to cooperatively construct a single statistical ensemble. Workers may join or leave the calculation asynchronously, allowing the available computational resources to vary
throughout the simulation.

Furthermore, since each child configuration $X_{\alpha\lambda}$ is uniquely specified by its parent identity $\alpha$ and its rotation vector $\bm{\theta}_{\alpha\lambda}$, only the selected molecular structures need to be reconstructed and retained. This substantially reduces the memory requirements
associated with atomistic ensemble growth.

The basic growth procedure is summarized in Algorithm~\ref{alg:mc2eg}, where both DOS estimation and multicanonical population selection can be
performed cooperatively by multiple workers.

\begin{algorithm}[t]
\small
\caption{\mc{} algorithm}
\label{alg:mc2eg}

\KwIn{Sequence $(A_1,\ldots,A_N)$, sampling parameters
$M_0,z,P_{\rm bin},\Delta E,\Delta R$,
population growth factor $f$,
maximum selection passes $p_{\max}$,
and energy cutoff $E_{\max}$.}

Initialize $M_0$ identical ACE--NME seeds\;
Set $\widehat G_0(b_0)=1$ and $B_0=1$\;

\For{$n=1,\ldots,N$}{

    $M\gets$ current parent population size\;
    Initialize $H_n=0$ and empty candidate pool\;

    \BlankLine
    \textbf{I. DOS estimation}\;

    \For{$\alpha=1,\ldots,M$}{
        \For{$\lambda=1,\ldots,z$}{
            Sample rotation vector $\bm{\theta}_{\alpha\lambda}$\;
            Generate child $X_{\alpha\lambda}$ by adding $A_n$\;
            Evaluate $E$ and $R$\;

            \If{$E\leq E_{\max}$}{
                Determine bin $b_{\alpha\lambda}$\;
                $H_n(b_{\alpha\lambda})\gets
                H_n(b_{\alpha\lambda})
                +\widehat G_{n-1}(b_\alpha)$\;
                Retain child in candidate pool\;
            }
        }
    }

    $B_n\gets$ number of occupied bins\;
    \If{$B_n=0$}{\Stop\ growth\;}

    $\displaystyle
    \widehat G_n(b)\gets\frac{B_{n-1}}{Mz}H_n(b)$\;

    \BlankLine
    \textbf{II. Multicanonical population selection}\;

    $M_n^\star\gets\max(M_0,P_{\rm bin}B_n)$\;

    \For{$p=1,\ldots,p_{\max}$}{

        Initialize empty selected population\;

        \ForEach{retained child $X_{\alpha\lambda}$}{

            $\displaystyle
            w_{\alpha\lambda}\gets
            \frac{M_n^\star}{B_n}
            \frac{\widehat G_{n-1}(b_\alpha)}
                 {H_n(b_{\alpha\lambda})}$\;

            Replicate child by stochastic rounding
            of $w_{\alpha\lambda}$\;
        }

        \If{population and flatness criteria are satisfied}{
            Promote selected children to parents\;
            \Break\;
        }

        $M_n^\star\gets f M_n^\star$\;
    }

    \If{selection remains unsuccessful}{
        \Stop\ growth\;
    }
}

\KwOut{Joint DOS $\widehat G_n(b)$ at each generation
and final multicanonical ensemble.}

\end{algorithm}

\begin{figure}[t]
\centering
\begin{tikzpicture}[
    font=\footnotesize,
    ensemble/.style={
        draw,
        rounded corners=2pt,
        fill=gray!12,
        text width=51mm,
        minimum height=11mm,
        align=center
    },
    worker/.style={
        draw,
        rounded corners=2pt,
        text width=21mm,
        minimum height=14mm,
        inner xsep=1.2mm,
        align=center
    },
    selection/.style={
        ensemble,
        fill=white
    },
    arrow/.style={
        -{Stealth[length=1.8mm]},
        semithick
    },
    connector/.style={
        semithick
    },
    feedback/.style={
        arrow,
        dashed
    }
]

\node[ensemble] (parent) {
    \textbf{Parent ensemble}\\
    $n-1$ residues
};

\node[worker, below=8mm of parent] (w2) {
    \textbf{Worker 2}\\
    Growth attempts\\
    Evaluate $E$ and $R$
};

\node[worker, left=2mm of w2] (w1) {
    \textbf{Worker 1}\\
    Growth attempts\\
    Evaluate $E$ and $R$
};

\node[worker, right=2mm of w2] (wW) {
    \textbf{Worker $W$}\\
    Growth attempts\\
    Evaluate $E$ and $R$
};

\node[ensemble, below=8mm of w2] (dos) {
    \textbf{Shared histogram and DOS}\\[2pt]
    $H_n(b)\longrightarrow\widehat G_n(b)$
};

\node[selection, below=6mm of dos] (select) {
    \textbf{Multicanonical selection}\\
    Replication and population control
};

\node[ensemble, below=6mm of select] (child) {
    \textbf{New parent ensemble}\\
    $n$ residues
};

\coordinate (fork) at ($(parent.south)+(0,-4mm)$);

\draw[connector] (parent.south) -- (fork);
\draw[arrow] (fork) -| (w1.north);
\draw[arrow] (fork) -- (w2.north);
\draw[arrow] (fork) -| (wW.north);

\coordinate (merge) at ($(dos.north)+(0,4mm)$);

\draw[connector] (w1.south) |- (merge);
\draw[connector] (w2.south) -- (merge);
\draw[connector] (wW.south) |- (merge);
\draw[arrow] (merge) -- (dos.north);

\draw[arrow] (dos.south) -- (select.north);
\draw[arrow] (select.south) -- (child.north);

\coordinate (loop) at ($(wW.east)+(3mm,0)$);

\draw[feedback] (child.east)
    -| (loop |- parent.east)
    -- (parent.east);

\end{tikzpicture}

\caption{Conceptual organization of one cooperative growth
generation. Independent workers generate child extensions
and evaluate their energetic and structural coordinates.
Their contributions are combined into a shared weighted
histogram and joint density-of-states estimate, which is
then used for multicanonical selection of the parent
ensemble for the next generation.}
\label{fig:cooperative}

\end{figure}
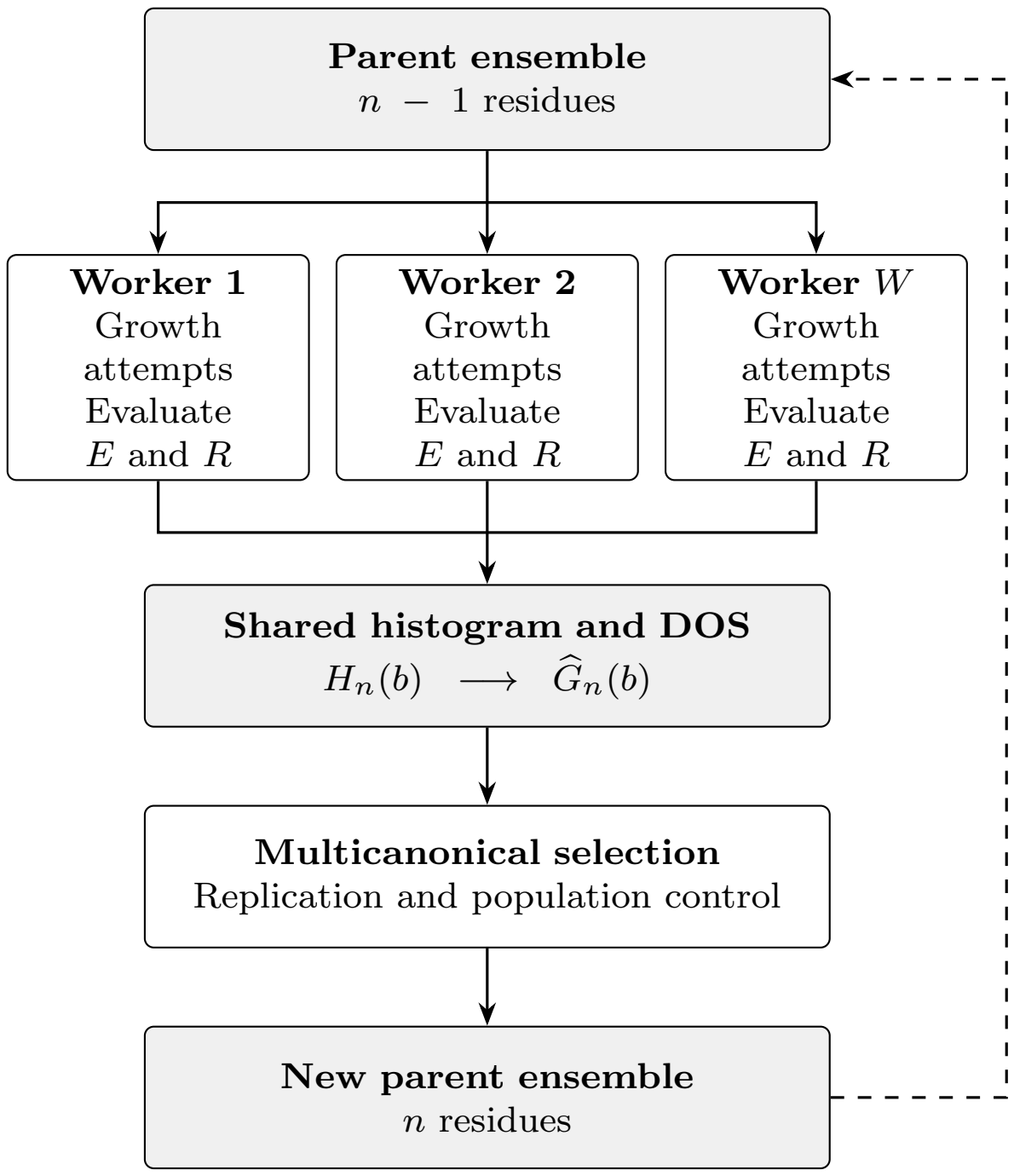

The organization of the cooperative growth procedure is illustrated schematically in Fig.~\ref{fig:cooperative}.

\section{Conclusions}\label{sec:conclusion}
We have extended the multicanonical Monte Carlo ensemble-growth method to atomistically resolved peptide chains in continuous
three-dimensional space. The method preserves the recursive relation between the densities of states of successive generations while incorporating the molecular geometry and rotational degrees of freedom of individual amino acids. The introduction of a joint density of states $g_n(E,R)$ extends multicanonical sampling to both energetic and structural coordinates, allowing the equilibrium distribution of molecular dimensions and its temperature dependence to be obtained from a single growth simulation. The normalized angular measure provides a well-defined configurational normalization of the DOS within the prescribed molecular representation, while the separation of DOS estimation from population selection lends itself naturally to the cooperative construction of a common molecular ensemble.

A distinctive feature of the method is its nondynamical
character. Unlike conventional Markov-chain methods based
on local configurational changes, ensemble growth does not
require a completed molecule to cross energy barriers through
successive conformational rearrangements. It therefore avoids
the relaxation mechanisms associated with conventional
critical slowing down, which may persist even in flat-histogram
Markov-chain simulations \cite{dayal2004,wu2005}. Instead,
the principal sampling challenges arise from configurational
attrition and correlations among configurations sharing
common growth histories. Stochastic replication mitigates
configurational attrition, while sufficiently large populations
help maintain conformational diversity.

As in other ensemble-growth methods, statistical correlations arise from the common ancestry of molecular configurations. For canonical ensemble growth, Higgs and Orland  \cite{higgs1991} showed, under the assumption of independent energy increments and in the limit $M_0\gg n\gg1$, that the effective number of statistically independent configurations scales as $M_0/n$. Although this result need not extend quantitatively to atomistic multicanonical growth, it illustrates the importance of maintaining sufficiently large populations and averaging over independent growth realizations. Similar statistical considerations arise in population annealing \cite{gessert2023}.

The generality of the molecular growth procedure, together with its independence from the particular molecular Hamiltonian and choice of collective variables, provides opportunities for extending the approach to other molecular chains and structural descriptors. The simultaneous construction of molecular ensembles and their densities of states provides a complementary framework for investigating the evolution of equilibrium structural and thermodynamic properties with both chain length and temperature. Numerical investigations of peptide and protein systems using the proposed method are currently underway and will be reported separately.

\begin{acknowledgments}
KLK acknowledges the International Institute of Nanotechnology for their support. The authors thank Todd Gingrich for his careful discussions on the topic. This work was supported by the National Institute of Health (NIH) under contract no. R01-GM115761.
\end{acknowledgments}

\end{document}